\documentclass[article]{aa}

\usepackage{graphicx}
\usepackage{natbib}
\usepackage{setspace}
\usepackage{txfonts}
\usepackage{colortbl}
\usepackage{amssymb}
\usepackage{xspace}
\usepackage{linenoaa}

\newcommand{\prot}{$P_\text{rot}$}

\newcommand{\teff}{$T_\text{eff}$}
\newcommand{\logg}{$\log\, g$}

\newcommand{\metal}{[M/H]}
\newcommand{\vir}{61\,Vir\xspace}
\newcommand{\xray}{\mbox{X-ray}\xspace}
\newcommand{\numax}{$\nu_\text{max}$}
\newcommand{\Dnu}{$\Delta\nu$}

\usepackage[shortlabels]{enumitem}

\definecolor{purple}{RGB}{102,0,204}
\definecolor{blue2}{RGB}{29,95,161}
\definecolor{orange}{RGB}{225,130,0}
\definecolor{green2}{RGB}{29,161,95}

\usepackage{hyperref,multirow}
\hypersetup{colorlinks,citecolor={blue2},linkcolor={blue2},urlcolor={blue2}}  

\begin{document}

\title{Asteroseismology and spectropolarimetry of 61 Virginis:} 
\subtitle{Improved age constraint and evidence for weakened magnetic braking}

\author{A.~R.~G.~Santos\inst{1,2,3} 
\and T.~S.~Metcalfe \inst{4} 
\and O.~Kochukhov \inst{5} 
\and T.~R.~Ayres \inst{6} 
\and S.~Basu \inst{7}
\and D.~L.~Buzasi \inst{8} 
\and K.~G.~Stassun \inst{9} 
\and J.~L.~van~Saders \inst{10} 
\and F.~Chiti \inst{10} 
\and A.~Chontos \inst{11} 
\and R.~R.~Costa \inst{2,3} 
\and G.~T.~Hookway \inst{12} 
\and T.~L.~Campante \inst{2,3} 
\and E.~Corsaro \inst{13} 
\and B.~Liagre \inst{14} 
\and S.~Mathur \inst{15,16} 
\and L.~Borg \inst{14} 
\and R.~A.~Garc\'ia \inst{1} 
\and M.~B.~Nielsen \inst{12} 
\and R.~Gafeira \inst{17,18} 
\and D.~B.~Palakkatharappil \inst{19} 
}

\institute{Universit\'e Paris-Saclay, Universit\'e Paris Cit\'e, CEA, CNRS, AIM, F-91191, Gif-sur-Yvette, France \\ 
\email{Angela.Santos@cea.fr}
\and Instituto de Astrof\'isica e Ci\^encias do Espa\c{c}o, Universidade do Porto, CAUP, Rua das Estrelas, 4150-762 Porto, Portugal
\and Departamento de F\'isica e Astronomia, Faculdade de Ciências, Universidade do Porto, Rua do Campo Alegre 687, 4169-007 Porto, Portugal
\and Center for Solar-Stellar Connections, WDRC, 9020 Brumm Trail, Golden, CO 80403, USA
\and Department of Physics and Astronomy, Uppsala University, Box 524, SE-75120 Uppsala, Sweden
\and Center for Astrophysics and Space Astronomy, 389 UCB, University of Colorado, Boulder, CO 80309, USA
\and Department of Astronomy, Yale University, PO Box 208101, New Haven, CT, 065208101, USA
\and Department of Astronomy and Astrophysics, University of Chicago, 5801 S. Ellis Ave., Chicago, IL 60637, USA
\and Department of Physics and Astronomy, Vanderbilt University, Nashville, TN 37235, USA
\and Institute for Astronomy, University of Hawai‘i, 2680 Woodlawn Drive, Honolulu, HI 96822, USA
\and Department of Physics and Astronomy, Dartmouth College, Hanover, NH, USA
\and School of Physics and Astronomy, University of Birmingham, Birmingham B15 2TT, UK
\and INAF-Osservatorio Astrofisico di Catania, Via S. Sofia 81, Catania, Italy
\and Universit\'e Paris Cit\'e, Universit\'e Paris-Saclay, CEA, CNRS, AIM, F-91191, Gif-sur-Yvette, France
\and Instituto de Astrof\'isica de Canarias (IAC), E-38205 La Laguna, Tenerife, Spain
\and Universidad de La Laguna (ULL), Departamento de Astrof\'isica, E-38206 La Laguna, Tenerife, Spain 
\and Geophysical and Astronomical Observatory, Faculty of Science and Technology, University of Coimbra, Rua do Observat\'orio s/n, PT3040-004, Coimbra, Portugal
\and Instituto de Astrof\'isica e Ci\^encias do Espa\c{c}o, Department of Physics, University of Coimbra, Rua Larga, PT3040-004 Coimbra, Portugal
\and Institut d'Astrophysique Spatiale (IAS), CNRS, Universit\'e Paris-Saclay, Orsay 91400, France
}
   
\date{\today}
   
\authorrunning{Santos, A. R. G., et al.}
\titlerunning{Asteroseismology and spectropolarimetry of 61 Vir}
 
\abstract
{The main-sequence exoplanet host star 61 Virginis (\vir) can provide a critical benchmark for testing stellar evolution and magnetic braking theories, but its fundamental properties---particularly its age---have remained poorly constrained. We combine 20\,s cadence photometry from the Transiting Exoplanet Survey Satellite (TESS) with high-resolution spectropolarimetry from the High Accuracy Radial velocity Planet Searcher (HARPSpol) to refine the physical properties of \vir and evaluate its rotational evolution. Using an ensemble of asteroseismic pipelines on the TESS light curve, we detect a power excess due to solar-like oscillations and determine the global asteroseismic parameters $\Delta\nu = 138.0_{-0.1}^{+0.2}\ \mu$Hz and $\nu_{\max} = 3133.8_{-93.3}^{+12.6}\ \mu$Hz. When combined with atmospheric and luminosity constraints, asteroseismic modeling yields a radius $R=0.965_{-0.026}^{+0.005}\ \text{R}_\odot$, a mass $M=0.941_{-0.068}^{+0.017}\ \text{M}_\odot$, and an improved age estimate of $7.9_{-1.0}^{+3.2}$~Gyr. From HARPSpol spectropolarimetry, we derive a dipole magnetic field strength $|B_{\rm d}| = 0.91 \pm 2.37$~G (upper limit of 3.28~G), consistent with a non-detection. Analysis of archival \xray data yields an estimated mass-loss rate of $0.16_{-0.10}^{+0.18}\ \dot{\text{M}}_\odot$, consistent with the value inferred directly from Ly$\alpha$ measurements. Combining these empirical constraints into a wind braking prescription yields a torque estimate of $(0.067_{-0.067}^{+0.289}) \times 10^{30}\text{ erg}$ at a Rossby number $\mathrm{Ro} = 1.018_{-0.109}^{+0.087}\ \mathrm{Ro}_\odot$. This places \vir in the weakened magnetic braking regime, with a torque that is nearly two orders of magnitude below the predictions of standard spin-down models. These results provide an additional constraint on magnetic braking in old main-sequence stars and support the hypothesis of a gradual collapse in the efficiency of the global stellar dynamo during the second half of main-sequence lifetimes.}


\maketitle
\nolinenumbers

\section{Introduction}\label{sec:intro}

Over the past five years, our understanding of magnetic stellar evolution in solar-type stars has been updated substantially. The first half of the evolutionary picture was established more than 50 years ago, when \cite{Skumanich1972} collected empirical data for a few young star clusters and the Sun to reveal that rotation rates and magnetic activity levels appear to decline together with the square root of stellar age. In the absence of empirical data for older stars, it was natural to extrapolate this power law to the second half of main-sequence lifetimes. However, the discovery of weakened magnetic braking \citep[WMB;][]{vanSaders2016} a decade ago in old \textit{Kepler} field stars motivated a fresh look at magnetic stellar evolution beyond middle age. This task was facilitated by \cite{Finley2018}, who described a method of obtaining direct estimates of the wind braking torque by combining observations from spectropolarimetry and Ly$\alpha$ or \xray measurements, along with constraints on the stellar rotation period, mass, and radius. The required observations were abundant for fast-rotating active stars \citep[e.g.,][]{See2019}, but measurements near and below the solar activity level were relatively rare because of the diminishing sensitivity of both spectropolarimetry and high-energy observations to such inactive targets. The solution was to focus on some of the brightest stars in the sky, and to obtain extremely high signal-to-noise (S/N) observations using the recently commissioned spectropolarimeter \citep[PEPSI;][]{Strassmeier2015} on the Large Binocular Telescope (LBT).

Placing the accumulated sample of 17 FGK stars on a common scale, \cite{Metcalfe2025b} suggested that WMB is caused by a collapse in the efficiency of the global stellar dynamo. The analysis combined observations of three late F-type stars \citep{Metcalfe2021, Metcalfe2025b}, six solar analogs \citep{Metcalfe2022, Metcalfe2024, Metcalfe2025b}, two late G-type stars \citep{Metcalfe2023a}, and six early K-type stars \citep{Metcalfe2025a}. The results revealed the gradual onset of WMB as stars approach a critical value of the Rossby number (Ro) slightly above the solar value, where the wind braking torque declines by up to two orders of magnitude over the second half of main-sequence lifetimes. The functional form of this gradual decline is consistent with the suggestion by \cite{CameronSchussler2017} that a mildly supercritical solar dynamo is currently undergoing a Hopf bifurcation\footnote{A Hopf bifurcation is a transition from a cycling to a non-cycling solution as a system parameter crosses a threshold value.}, and it coincides with the gradual disappearance of Sun-like activity cycles \citep{Metcalfe2017, Metcalfe2026}. A strong deviation from the predictions of standard rotational evolution models \citep[without WMB;][]{vanSaders2013} is apparent directly in observations of the dipole magnetic field strength as well as the \xray luminosity.

The exoplanet host star 61 Virginis (\vir, HD\,115617, TIC\,422478973; V=4.7) can provide an additional constraint on WMB to bolster the limited sample of late G-type targets. It is one of only a few stars with a directly inferred mass-loss rate from Ly$\alpha$ measurements \citep{Wood2005}, and it is among the few targets cooler than the Sun with an asteroseismic detection \citep{Campante2024,Lund2025} to provide precise stellar properties. It hosts a system of three low-mass planets on short-period orbits \citep{Vogt2010}, as well as a resolved debris disc extending from $\sim$30 to 150 au \citep{Bryden2006, Wyatt2012, Marino2017} and viewed at a high inclination \citep[$i\sim\!77^\circ$;][]{Wyatt2012}. The star has approximately solar metallicity \citep[e.g.][]{Valenti2005,Sousa2008,Sousa2021} and is generally classified as an old, magnetically inactive solar analog based on its low chromospheric activity \citep[e.g.][]{Henry1996, Wittenmyer2006, Hall2007, yu2024}. However, its age remains poorly constrained, with estimates ranging from $\sim$4.6 to 13 Gyr depending on the method and adopted stellar models \citep[e.g.][]{Wright2004, Valenti2005, Takeda2007_age, Vican2012, bensby2014}. 

In Section~\ref{sec:data}, we present new and archival observations of \vir, including time-series photometry from the Transiting Exoplanet Survey Satellite \citep[TESS;][]{Ricker2014} and spectropolarimetry from the High Accuracy Radial velocity Planet Searcher \citep[HARPS;][]{Mayor2003} in polarimetric mode \citep[HARPSpol;][]{Piskunov2011,Snik2011}. In Section~\ref{sec:seismic}, we describe the asteroseismic analysis and modeling. In Section~\ref{sec:braking} we use the observational constraints to estimate the current wind braking torque of \vir, demonstrating that it is clearly within the WMB regime. Finally, in Section~\ref{sec:conclusions}, we summarize and discuss our conclusions.

\section{Observations}\label{sec:data}

\subsection{TESS photometry}\label{sec:TESSobs}

TESS observed \vir at a short cadence of 20 seconds during Sectors 64 and 91. \citet{Lund2025} analyzed the data collected during Sector 64 and reported a positive asteroseismic detection for \vir. While being able to constrain the global asteroseismic parameters (see Table~\ref{tab:allseismic}), the authors concluded that no individual mode frequencies could be reliably extracted. 

\begin{figure}[t]
    \centering
    \includegraphics[width=\hsize]{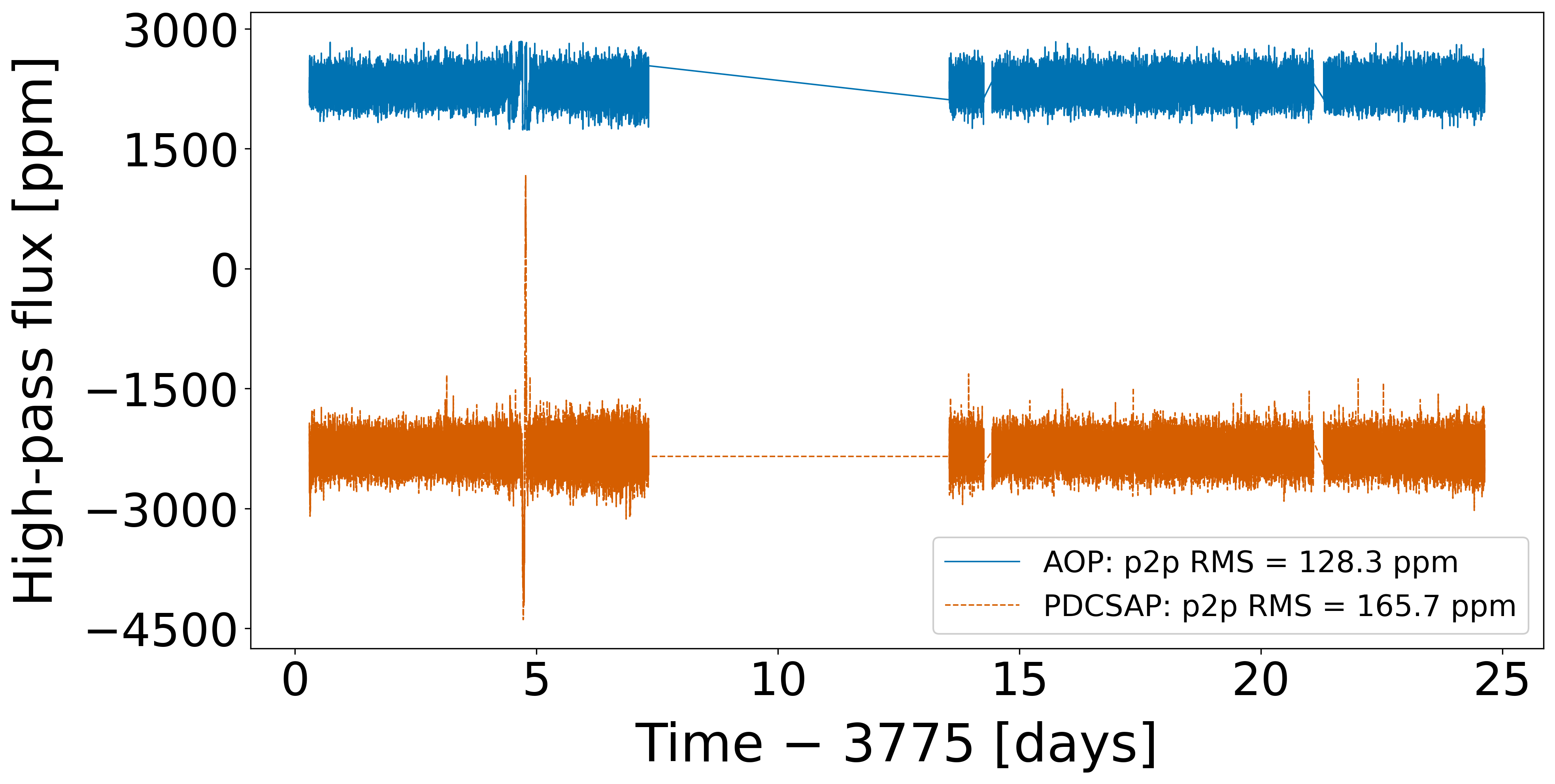}
    \caption{Aperture-Optimized Photometry (AOP) light curve (blue) and SPOC PDCSAP light curve (orange) for TESS Sector~91, showing modest but significant improvement in noise level using the AOP algorithm.}
    \label{fig:AOP_LC}
\end{figure}

We extracted our own light curves using an Aperture-Optimized Photometry (AOP) method. In what follows we summarize the data extraction and calibration, for details see \citet[][]{Nielsen2020} and \citet{Metcalfe2023b}. 
Following initial preparation of the TESS target pixel files (TPFs), we generated a time series for each pixel, then combined pixels to optimize a figure of merit based on the sum of the first differences of the light curve, which effectively whitens the time series and corrects for nonstationary behavior. We then detrended the resulting light curve against centroid pixel coordinates, and applied a high-pass filter to remove long-term drifts. In Appendix~\ref {app:LC}, we compare the final AOP light curve with those corresponding to the intermediate steps of the data calibration. For both Sectors 64 and 91, the resulting apertures were slightly smaller than those adopted by the SPOC PDCSAP \citep[Science Processing Operations Center; Pre-search Data Conditioning Simple Aperture Photometry; ][]{Caldwell2020} pipeline (72 vs.\ 76 pixels for Sector 64, and 62 vs.\ 80 pixels for Sector 91). The final light curves showed a 2\% improvement in point-to-point RMS (Root Mean Square) for Sector 64 and a 23\% improvement for Sector 91 (see Fig.~\ref{fig:AOP_LC}).

For the asteroseismic analysis, we computed the power spectral density (PSD) using a Lomb-Scargle periodogram \citep{Lomb1976,Scargle1982}, as implemented in the \texttt{astropy} package \citep{astropy:2013,astropy:2018,astropy:2022}. The analysis of this power spectrum is described in Sect.~\ref{sec:seismic}. Regarding surface rotation from TESS photometry, we are unable to robustly determine whether the observed long-term modulation is associated with stellar activity or, for example, instrumental artifacts. We analyzed Quick-Look Pipeline \citep[QLP;][]{Huang2020_QLP, Huang2020_QLP2, Kunimoto2021_QLP, Kunimoto2022_QLP} light curves available from the Mikulski Archive for Space Telescopes (MAST)\footnote{\url{doi.org/10.17909/t9-r086-e880}}, and extracted independent light curves using the \texttt{unpopular} aperture photometry pipeline \citep{Hattori2022_unpopular}. Both data sets were further processed with \texttt{pyTADACS} \citep[][Palakkatharappil et al. in prep., following \citealt{Garcia2011}]{Garcia2024} to remove outliers, correct discontinuities, and stitch together different sectors. Despite these efforts, the origin of the long-term modulation remains uncertain. The different data products show limited agreement on long timescales, but all of them display a similar modulation in Sector~64, corresponding to a period longer than $\sim$20 days. A single sector, however, is insufficient to reliably constrain such a periodicity or establish its physical origin. Previous works, based on ground-based Ca {\sc ii} H\&K data \citep[e.g.][]{Baliunas1996_obs, Henry1996, Wright2004, Hall2007, yu2024}, found \vir to be a weakly active star with relatively slow rotation. The reported values for the rotation period, $P_\text{rot}$, range from $\sim$29 to 33 days. Therefore, any rotational signal in \vir is expected to be of low amplitude and consequently difficult to detect in white-light photometry, particularly over the short TESS observing baseline for this star.

\subsection{Spectropolarimetry and large-scale magnetic field}\label{sec:polarimetry}

We observed \vir on 2024 July 14 with HARPSpol. This instrument provides simultaneous intensity (Stokes~$I$) and circular polarization (Stokes~$V$) spectra at a resolving power of $\sim$110,000, covering 379-691~nm with a gap at 526-534~nm. The observations span about 1.4~h, comprising 6 independent polarization sequences. Each sequence consists of four 185~s sub-exposures obtained with different orientations of the quarter-wave plate, following the standard beam-exchange scheme for high-resolution spectropolarimetry \citep{Donati1997,Bagnulo2009}. Data reduction was carried out with the \texttt{REDUCE} package \citep{Piskunov2002} as described in \citet{Rusomarov2013}, yielding a typical S/N ratio of $\sim$300 per pixel at $\lambda=550$~nm for each of the six observations.

Given the low amplitude of polarization signatures in individual spectral lines of cool stars, we applied the least-squares deconvolution \citep[LSD;][]{Donati1997,Kochukhov2010} technique to extract mean Stokes~$I$ and $V$ profiles. The procedure follows that described for the solar-analog subgiant $\beta$\,Hyi \citep{Santos2025b}. The line mask was constructed using the VALD database \citep{Ryabchikova2015}, adopting $T_{\rm eff}=5500$~K, $\log g=4.5$~dex, and solar metallicity, comparable to the atmospheric parameters reported for \vir in the literature \citep[][see also Sect.~\ref{sec:sed}]{Valenti2005, Brewer2016}. Selecting lines deeper than 10\% of the continuum and excluding broad features and telluric regions resulted in 5456 usable metal lines. LSD profiles were computed for each of the six observations and subsequently averaged, reaching a polarimetric sensitivity of $1.3\times10^{-5}$ per 0.8~km s$^{-1}$ bin in Stokes~$V$.

\begin{figure}[t]
    \centering
    \includegraphics[width=\hsize]{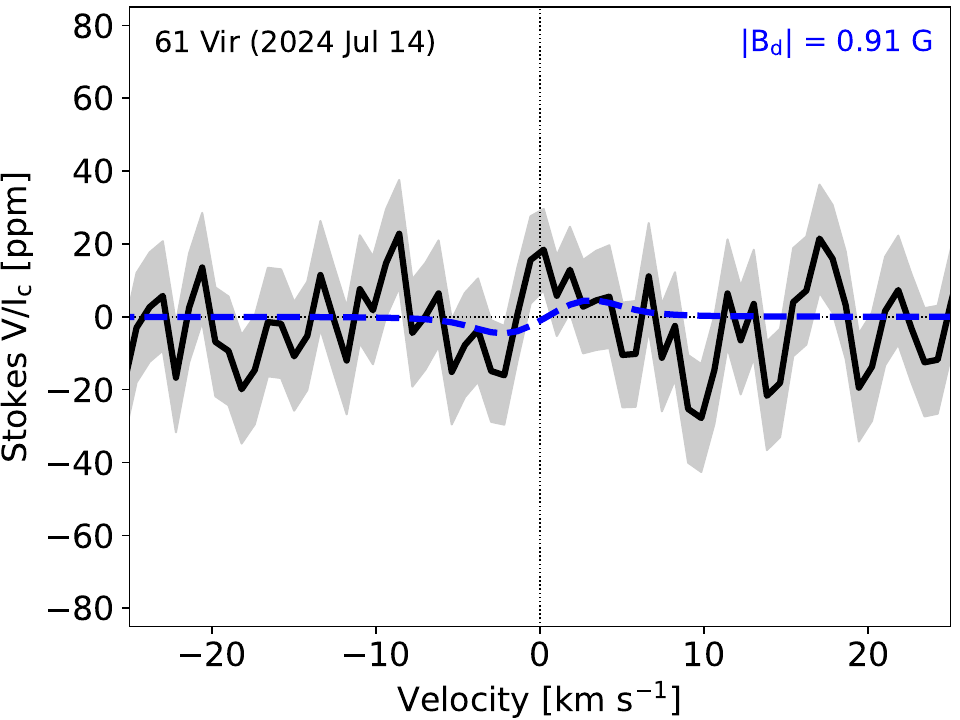}
    \caption{Stokes~$V$ polarization profile for \vir from HARPSpol observations on 2024 July 14. The mean profile is shown as a black line with uncertainties indicated by the gray shaded area. The dashed blue line is an axisymmetric model profile assuming dipole morphology with the inclination fixed to the orientation of the debris disk ($i = 77^\circ$).}
    \label{fig:StokesV}
\end{figure}

The resulting mean Stokes~$V$ profile (Fig.~\ref{fig:StokesV}) does not reveal a clear Zeeman signature. The corresponding false alarm probability is 0.6. The mean longitudinal magnetic field derived from the combined LSD profile is also consistent with a non-detection: $\langle B_{\rm z} \rangle=0.25\pm0.15$~G. We nevertheless derive a formal strength of the axisymmetric dipolar field of $B_{\rm d}=-0.91\pm2.37$~G, yielding an upper limit of 3.28~G on $|B_{\rm d}|$. These results correspond to the best-fit model of the observed LSD Stokes~$V$ profile, obtained using the modeling procedure of \citet{Metcalfe2019}. The stellar inclination cannot currently be constrained from asteroseismology due to the small number of detected oscillation modes and their low S/N ratio (Sect.~\ref{sec:seismic}). Assuming spin-disk alignment, we adopt a stellar inclination of $i=77^\circ\pm 4^\circ$, corresponding to the inclination of the resolved debris disk \citep{Wyatt2012}. Following \cite{Bowler2023}, the inclination predicted from $v \sin i$, $P_{\rm rot}$, and $R$ (Sect.~\ref{sec:sed}) is $i={74^\circ}^{+11^\circ}_{-16^\circ}$, consistent with the debris disk. The uncertainty in the adopted inclination has a negligible effect on the uncertainty in $|B_{\rm d}|$, which is dominated by the noise in the Stokes~$V$ profile.

\subsection{X-ray luminosity and mass-loss rate}\label{sec:xray}

We followed the procedures described by \cite{Ayres2025} to obtain an \xray luminosity for \vir, and we adopted the empirical relation of \cite{Wood2018} to estimate the mass-loss rate $\dot{M}$ from the resulting \xray surface flux $F_{\rm X}$. Our approach to determine an \xray luminosity involved reconciling the two available measurements from the ROentgen SATellite \citep[ROSAT;][]{Trumper1982} Position Sensitive Proportional Counter (PSPC) and High Resolution Imager (HRI) instruments with the adopted stellar properties. Count rates were converted to \xray fluxes at Earth using an optimization scheme based on a grid of coronal emission-measure models, including a model-based determination of optimum energy conversion factors for each instrument \citep[for details see][]{Ayres2025}. The X-ray luminosity ($L_{\rm X}$) estimates from ROSAT PSPC and HRI are, respectively, $(0.48 \pm 0.08) \times 10^{27}$~erg~s$^{-1}$ and $(0.49 \pm 0.21) \times 10^{27}$~erg~s$^{-1}$.  We adopted the more precise measurement, as the PSPC offers higher sensitivity to stellar coronal emission and moderate energy resolution, allowing a better-constrained conversion from count rate to X-ray flux \citep[e.g.][]{Ayres2003,Ayres2009}. We combined $L_{\rm X}$ with the stellar radius $R$ derived in Sect.~\ref{sec:sed} to obtain $F_{\rm X}$, yielding a prediction of $\dot{M}$ from the empirical relation $\dot{M} \propto F_{\rm X}^{1.29\pm0.16}$ in \cite{Wood2018}. The resulting mass-loss rate is $\dot{M} = 0.16^{+0.18}_{-0.10}\ \dot{\rm M}_\odot$, with an uncertainty from the factor of two systematic error \citep[][their Section 2]{Wood2005} combined in quadrature with the errors on $L_{\rm X}$,  $R$, and the power-law exponent. This is marginally below but consistent with the value inferred directly from Ly$\alpha$ measurements ($\dot{M} = 0.3\ \dot{\rm M}_\odot$) by \cite{Wood2005}.

\subsection{Stellar properties}\label{sec:sed}

As in \cite{Metcalfe2025b}, we adopted spectroscopic parameters from \cite{Valenti2005}, including the effective temperature $T_{\rm eff}=5571 \pm 44$~K, surface gravity $\log g=4.47 \pm 0.06$~dex, metallicity $\mathrm{[M/H]}=0.09 \pm 0.03$~dex, and projected rotational velocity $v \sin i=2.2 \pm 0.5\ \mathrm{km~s}^{-1}$. We note that the atmospheric parameters from \citet{Valenti2005} are in good agreement with other literature values for \vir. Namely, the \teff\ values range from 5538 to 5577 K, while \logg\ ranges from 4.36 and 4.47 dex and [Fe/H] ranges from $-$0.020 to 0.006 dex \citep{Valenti2005,Ecuvillon2006,Sousa2008,vonBraun2014,Rathsam2023}.

We used the parameters above from \citet{Valenti2005} to obtain constraints on the stellar luminosity and radius from an analysis of the broadband spectral energy distribution (SED), following the approach described by \cite{Stassun2016} and \cite{Stassun2017, Stassun2018}. For \vir this analysis relied on $UBV$ magnitudes from \cite{Mermilliod2006}, Str\"omgren $ubvy$ magnitudes from \cite{Paunzen2015}, and $JHK_S$ magnitudes from 2MASS, sampling the stellar SED from 0.35--2.2~$\mu$m. We fit the available data using Kurucz stellar atmosphere models with the adopted spectroscopic parameters and the extinction $A_V$ fixed at zero for this nearby star \citep[$d=8.5$~pc; e.g.][]{Gaia_DR3}. We integrated the resulting model SED to determine the bolometric flux at Earth, and we combined this with the \textit{Gaia} DR3 parallax \citep[][where DR stands for data release]{Gaia_DR3} to calculate the bolometric luminosity $L_{\rm bol}=0.773 \pm 0.036\ \text{L}$. This value is reasonable agreement with the literature values ranging from 0.806 to 0.822 $\text{L}_\odot$ \citep{Valenti2005,Sousa2008,vonBraun2014}. The values of $L_{\rm bol}$ and $T_{\rm eff}$ yield the stellar radius $R=0.945 \pm 0.015\ \text{R}_\odot$ from the Stefan-Boltzmann relation, while the stellar mass $M=1.009 \pm 0.061\ \text{M}_\odot$ was derived from the spectroscopic parameters using the eclipsing-binary-based empirical relations of \cite{Torres2010}.

\section{Asteroseismology of 61\,Vir}\label{sec:seismic}

\subsection{Asteroseismic analysis}\label{sec:seismic_obs}

\begin{figure}[t]
    \centering
    \includegraphics[width=\hsize]{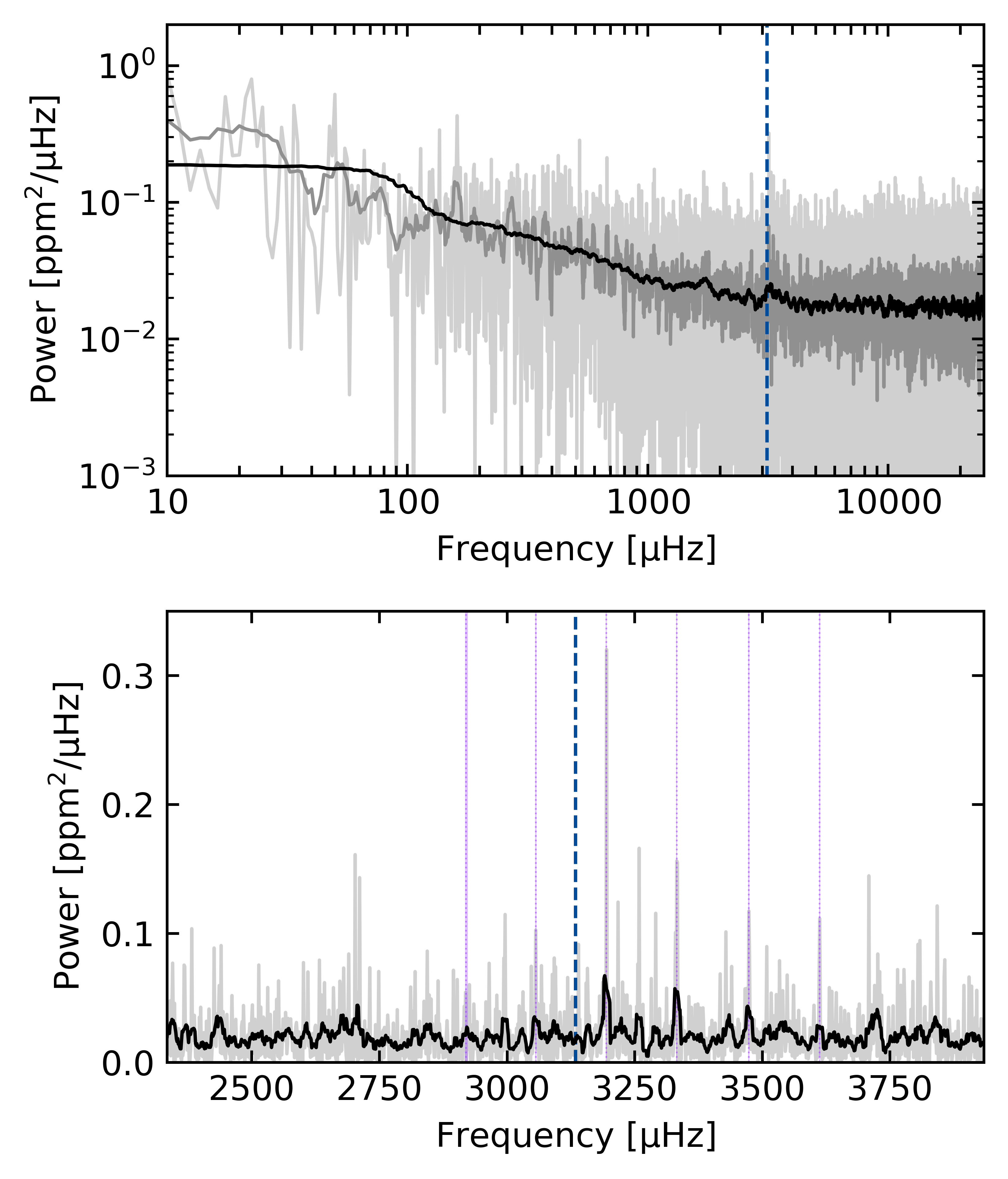}
    \caption{Power spectrum density (PSD) of the TESS light curve for \vir (light gray). The bottom panel shows a zoom-in within a window of $\pm 800\ \mu$Hz around \numax, marked by the blue dashed line. For illustration, the dark gray and black curves show versions of the smoothed PSD. The purple dotted lines and shaded regions correspond to the identified $\ell=1$ mode frequencies and the respective uncertainties.}
    \label{fig:psd}
\end{figure}

The asteroseismic analysis was carried out independently using five pipelines: \texttt{PBjam} \citep{Nielsen2021,Nielsen2025}, \texttt{FAMED} \citep{Corsaro2020}, \texttt{A2Z} \citep{Mathur2010b}, \texttt{pyA2Z} \citep[][in prep.]{Liagre2025}, and \texttt{pySYD} \citep{Chontos2022}. Figure~\ref{fig:psd} shows the PSD of the TESS light curve for \vir. Owing to the relatively low S/N ratio, the characteristic comb-like pattern of solar-like oscillations is not clearly visible. Nonetheless, all pipelines consistently identify a power excess attributable to oscillation modes and provide estimates of the global asteroseismic parameters \Dnu\ and \numax. The inferred values are in reasonable agreement between methods and are broadly consistent with literature estimates \citep[e.g.][see Appendix~\ref{app:seismic}]{Lund2025}.

Among the pipelines, \texttt{PBjam} was able to characterize the oscillation signal further and recover a small number of individual $\ell=1$ modes (Appendix~\ref{app:seismic}). The other pipelines support the presence of a single prominent ridge, although they were not able to robustly extract individual mode frequencies. The available oscillation spectrum does not provide sufficient constraints to independently determine the stellar inclination (Sect.~\ref{sec:polarimetry}). We adopt the global asteroseismic parameters derived with \texttt{PBjam}, $\Delta\nu=138.0_{-0.1}^{+0.2}\,\mu\text{Hz}$ and $\nu_\text{max}=3133.8^{+12.6}_{-93.3}\,\mu\text{Hz}$, while the results from the other pipelines provide independent validation (Table~\ref{tab:allseismic}). The \texttt{PBjam} uncertainties are considerably smaller than those of the other pipelines. This is consistent with the results in \cite{Hookway2025}, who showed improved precision and a reduced spread across their target sample. Using the seismic parameters from \texttt{PBjam}, the authors obtain median fractional uncertainties of 1.3\% in radius and 3.6\% in mass.

\subsection{Asteroseismic modeling}\label{sec:seismic_model}

We inferred the fundamental properties of \vir through stellar modeling using the global asteroseismic parameters derived in Sect.~\ref{sec:seismic_obs}. These constraints were combined with spectroscopic measurements of the effective temperature \teff\ and metallicity [M/H] \citep{Valenti2005}, as well as the bolometric luminosity $L_\text{bol}$ (Sect.~\ref{sec:sed}). The modelling was done with the Yale-Birmingham pipeline \citep[YB;][]{YB1, YB2, YB3}. The pipeline uses an underlying grid of models that was constructed using the Yale Rotating Evolution Code \citep[\texttt{YREC};][]{DemarqueYREC2008}. We used the same procedure as well as the same grid of models as described in Section~3.2 of \citet{Metcalfe2021}.

{\setlength{\extrarowheight}{2.5pt}

\begin{table}[t]
\centering
\caption{Adopted properties of the exoplanet host star 61\,Vir.\label{tab1}}
\begin{tabular}{lcc}
\hline\hline
& \vir & Source \\\hline
\teff\ (K) & $5571 \pm 44$ & (1) \\
\metal\ (dex) & $0.09 \pm 0.03$ & (1) \\
\logg\ (dex) & $4.47 \pm 0.06$ & (1)\\
$v\sin i$ (km s$^{-1}$) & $2.2 \pm 0.5$ & (1)\\
$i$ ($^\circ$) & $77 \pm 4$ & (2) \\
$\log R'_\text{HK}$  (dex) & $-$5.001 & (3) \\
\prot\ (days) & $29.0 \pm 0.5$ & (3) \\
$|B_\text{d}|$ (G) & $0.91 \pm 2.37$ & (4)\\
$L_\text{X}$ ($10^{27}$~erg~s$^{-1}$) & $0.48 \pm 0.08$ & (5) \\
Mass-loss rate ($\dot{\rm M}_\odot$) & $0.16^{+0.18}_{-0.10}$ & (5) \\
Luminosity ($\text{L}_\odot$) & $0.773 \pm 0.036$ & (6) \\
SED~Radius ($\text{R}_\odot$) & $0.945 \pm 0.015$ & (6)\\
Spectroscopic~Mass ($\text{M}_\odot$) & $1.009 \pm 0.061$ & (6)\\
\Dnu\ ($\mu$Hz) & $138.0_{-0.1}^{+0.2}$ & (7)\\
\numax\ ($\mu$Hz) & $3133.8^{+12.6}_{-93.3}$ & (7)\\
Asteroseismic Radius ($\text{R}_\odot$) & $0.965^{+0.005}_{-0.026}$ & (8)\\
Asteroseismic Mass ($\text{M}_\odot$) & $0.941^{+0.017}_{-0.068}$ & (8)\\
Asteroseismic Age (Gyr) & $7.9^{+3.2}_{-1.0}$ & (8)\\\hline
Rossby number (Ro$_\odot$) & $1.018^{+0.087}_{-0.109}$ & (9) \\
Torque ($10^{30}$~erg) & $0.067^{+0.289}_{-0.067}$  & (9) \\ \hline\hline
\end{tabular}
\tablebib{(1)~\citet{Valenti2005}; (2)~\citet{Wyatt2012}; (3)~\citet{Baliunas1996_obs}; 
(4)~Sect.~\ref{sec:polarimetry}; (5)~Sect.~\ref{sec:xray}; (6)~Sect.~\ref{sec:sed}; 
(7)~Sect.~\ref{sec:seismic_obs}; (8)~Sect.~\ref{sec:seismic_model}; 
(9)~Sect.~\ref{sec:braking}.}
\end{table}
}

Thanks to asteroseismology, we constrain the age of \vir to be $7.9_{-1.0}^{+3.2}$ Gyr. This result confirms the previously inferred status of \vir as an old solar analog based on its weak activity. Our age estimate falls within the broad 8.4~Gyr range reported in the literature (Sect.~\ref{sec:intro}), providing a factor-of-two tighter constraint. We estimate the stellar radius and mass to be $R=0.965^{+0.005}_{-0.026}\, \text{R}_\odot$ and $M=0.941^{+0.017}_{-0.068}\, \text{M}_\odot$, respectively. Both values are in good agreement with the inferences in Sect.~\ref{sec:sed} as well as previous determinations ($R\simeq0.963$-$1.027\,\text{R}_\odot$ and $M\simeq0.930$-$0.999\,\text{M}_\odot$; \citealt{Valenti2005,Takeda2007,vonBraun2014,Sousa2021}).

To further assess the robustness of the inferred stellar properties, we carried out complementary modeling runs (Appendix~\ref{app:modeling}). The first run also used the global asteroseismic constraints but in a different modeling framework (different stellar evolution code and input physics), while the second set of runs included the individual $\ell=1$ mode frequencies (Table~\ref{tab:ell1}). As there are only a few frequencies and they have a relatively low S/N ratio, they are not adopted as the primary seismic constraints. The results of these additional modeling experiments are presented in Appendix~\ref{app:modeling}. Overall, the results of the different approaches are consistent, with a relative dispersion of $0.7\%$ in radius, $1.2\%$ in mass, and $16.5\%$ in age.

\section{Wind braking torque}\label{sec:braking}

We now estimate the wind braking torque of \vir following the prescription of \cite{Finley2018}\footnote{\url{https://github.com/travismetcalfe/FinleyMatt2018}}. We place our estimate on the same torque scale as the sample in \cite{Metcalfe2025b} by adopting the large-scale magnetic field strength from spectropolarimetry (Sect.~\ref{sec:polarimetry}), the mass-loss rate from the \cite{Wood2018} empirical relation with \xray surface flux (Sect.~\ref{sec:xray}), the rotation period from \citet{Baliunas1996_obs}, and the stellar radius and mass from SED fitting and spectroscopic parameters (Sect.~\ref{sec:sed}). The resulting torque estimate is $(0.067^{+0.289}_{-0.067}) \times 10^{30}$~erg. Alternatively, we could consider the asteroseismic properties together with the mass-loss rate of 0.3~$\dot{M}_\odot$ inferred directly from Ly$\alpha$ measurements \citep{Wood2005}. This value is slightly higher but consistent with the estimate from the empirical relation in Sect.~\ref{sec:xray} ($\dot{M} = 0.16^{+0.18}_{-0.10}\ \dot{M}_\odot$). The asteroseismic radius and mass also differ slightly from those inferred from the SED and spectroscopy (Table~\ref{tab1}). If we substitute the Ly$\alpha$ mass-loss rate and asteroseismic properties into the \cite{Finley2018} prescription, the resulting torque estimate is $(0.103^{+0.248}_{-0.103}) \times 10^{30}$~erg, well within the uncertainty of the value adopted in Table~\ref{tab1}.

\begin{figure}[t]
    \centering
    \includegraphics[width=\hsize]{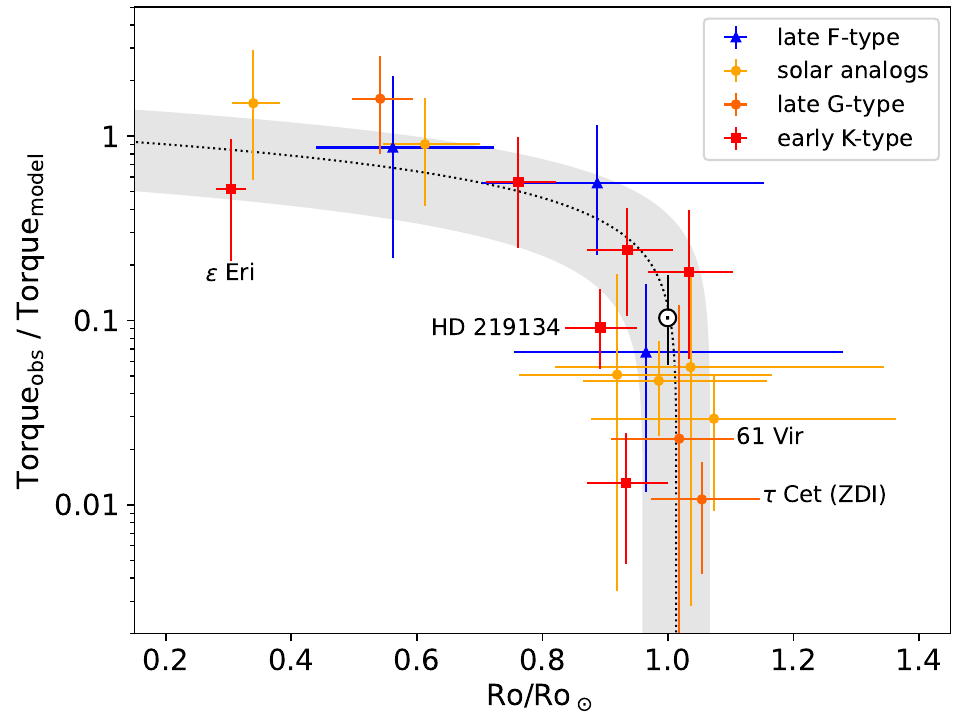}
    \caption{Ratio of the observationally estimated and model wind braking torque as a function of Ro normalized to the solar value. The dotted line with the 95\% confidence interval in gray illustrates the fit described in \cite{Metcalfe2025b}. The new point for \vir and the update for $\tau$\,Cet from the ZDI map in \cite{Chiti2025} are labeled, along with the other two stars that have directly inferred mass-loss rates.}
    \label{fig:Torque}
\end{figure}

To place \vir on a uniform Ro scale, we follow the modeling procedure described in \cite{Metcalfe2025b} using the same \texttt{YREC} stellar models from \cite{vanSaders2013}. The resulting value of $\mathrm{Ro = 1.018^{+0.087}_{-0.109}\ Ro_\odot}$ is slightly above the critical value for global dynamo excitation $(\mathrm{Ro_{crit} = 1.014 \pm 0.026\ Ro_\odot})$ determined by \cite{Metcalfe2025b}, consistent with the 40~yr record of ``flat activity'' for this star \citep{Baum2022}. Figure~\ref{fig:Torque} shows the ratio of the observationally estimated and model wind braking torque as a function of Ro, normalized so that unity represents agreement with standard spin-down models that do not include WMB. We reproduce the sample from \cite{Metcalfe2025b}, which shows agreement with standard spin-down models at low Ro but reveals torques that are up to two orders of magnitude below the predictions as Ro approaches $\mathrm{Ro_{crit}}$. The new point for \vir is labeled, falling squarely in the WMB regime with a wind braking torque among the lowest from the stars in the sample. If we substitute the asteroseismic properties into the modeling procedure, the resulting value of $\mathrm{Ro = 0.905^{+0.082}_{-0.068}\ Ro_\odot}$ is marginally lower than the value adopted in Table~\ref{tab1}, but still well within the WMB regime\footnote{The ``WMB regime'' is the range of Ro values where stars are observed to deviate significantly from the predictions of standard spindown models, e.g. stars that are not consistent with unity in Fig.~4.}. The new point for \vir joins only two other late G-type stars in the sample (orange points), including the active star 61\,UMa and the flat activity star $\tau$\,Cet \citep{Metcalfe2023a}. It is also one of only four stars in the sample with a directly inferred mass-loss rate from Ly$\alpha$ measurements, including the active star $\epsilon$\,Eri along with HD\,219134 and $\tau$\,Cet \citep{Wood2018}.

The point for $\tau$\,Cet in Figure~\ref{fig:Torque} reflects an updated analysis, where we incorporated equivalent polar field strengths for the dipole, quadrupole, and octupole components of the magnetic field $(B_{\rm d}, B_{\rm q}, B_{\rm o})$ derived from the Zeeman Doppler Imaging (ZDI) map published by \cite{Chiti2025}. Following the analysis procedures described by \cite{Metcalfe2024}, the resulting field strengths are $B_{\rm d}=0.31$~G, $B_{\rm q}=0.10$~G, and $B_{\rm o}=0.03$~G. For comparison, the original analysis by \cite{Metcalfe2025b} adopted $B_{\rm d}=0.86 \pm 0.34$~G, making the conservative assumption that the observed Stokes~$V$ profile was entirely due to a dipole field (which maximizes the torque). Adopting the other observational inputs from \cite{Metcalfe2025b}, the updated torque for $\tau$\,Cet is $(0.012 \pm 0.007) \times 10^{30}$~erg, down from the original estimate of $(0.030^{+0.041}_{-0.023}) \times 10^{30}$~erg, but consistent and substantially more precise. The quoted uncertainty is the 16\textsuperscript{th}-84\textsuperscript{th} percentile interval from 500,000 Monte Carlo trials, propagating each parameter's uncertainty through the \cite{Finley2018} prescription. The revised torque for $\tau$\,Cet is now the weakest relative to standard spin-down predictions, slightly below the (also metal-poor) K dwarf HD\,103095.

\section{Conclusions and Discussion}\label{sec:conclusions} 

Sun-like stars generally spin down over time, following the relation described by \citet{Skumanich1972}. However, stars approaching the middle of their main-sequence lifetimes tend to rotate faster than standard models predict \citep[e.g.][]{angus2015,vanSaders2016,hall2021}. This hints at a change in the efficiency of magnetic braking during the second half of the main-sequence lifetime. This phenomenon has been linked to a critical Rossby number \citep[Ro$_{\rm crit}$;][]{vanSaders2016,Metcalfe2022,Metcalfe2025b}. The exoplanet host star \vir, slightly cooler and less massive than the Sun and with solar metallicity, provides a valuable benchmark for investigating this transition. In this work, we combined asteroseismology from TESS photometry with HARPSpol spectropolarimetry to probe the evolutionary status of this star. Despite the low S/N ratio of TESS data, the asteroseismic analysis confirms \vir as an old solar analog with a significant improvement in the age constraint of $7.9^{+3.2}_{-1.0}$ Gyr. Its Ro is slightly above Ro$_\odot$, suggesting that \vir is within the WMB regime. To confirm this status, we turned to HARPSpol whose observations yielded no significant detection of a large-scale dipolar field, with an upper limit of 3.28 G. The mass-loss rate and wind braking torque were estimated by combining the magnetic field constraints with ROSAT \xray data, as well as other stellar properties such as rotation period, mass, and radius. The estimated mass-loss rate is in reasonable agreement with the direct measurement from Ly$\alpha$ \citep{Wood2005, Wood2018}. The inferred torque, about two orders of magnitude smaller than predicted by standard models, provides further evidence for a decline in the efficiency of the global dynamo in the late main-sequence evolution of Sun-like stars.

Our results may have significant implications for the evolution of both the debris disk and the exoplanets in the \vir system. Similar to $\tau$\,Cet, the low mass-loss rate of \vir suggests that its astrosphere may be smaller than the extent of its debris disk. This leads to the intriguing possibility that the outer regions of the debris disk might be exposed to ``sandblasting'' from dust in the interstellar medium \citep[see][their Sect.~5.2]{Wood2026}. The three exoplanets in the \vir system include an inner super-Earth and two Neptunes with orbital separations between 0.05 and 0.5 au \citep{Vogt2010}. During the first half of the main-sequence lifetime, this region would have been subjected to intense high-energy radiation and charged particle flux from the stellar wind---challenging conditions for the retention of planetary atmospheres. However, our new understanding of magnetic stellar evolution beyond middle age suggests that the transition to WMB is accompanied by a substantial softening of the radiation and wind environment \citep[see][their Fig.3b]{Metcalfe2025b}. In contrast to standard evolution models, this may lead to a prolonged phase of relative stability in exoplanetary space weather during the second half of main-sequence lifetimes.

We obtained HARPSpol observations for nine additional inactive FGK stars in 2024, aside from $\beta$\,Hyi \citep{Santos2025b} and \vir. Seven of these targets have Stokes~$V$ profiles that are consistent with non-detections, but one target (HD\,154577) shows a definite detection and another (HD\,117105) a marginal detection. As illustrated above for \vir, even the non-detections can provide meaningful constraints on the wind braking torque and yield interesting tests of WMB. All nine of our other HARPSpol targets have \xray measurements available from ROSAT, and seven have additional data from Chandra \citep{Weisskopf2002}, XMM-Newton \citep[X-ray Multi-Mirror;][]{jansen2001}, or eROSITA \citep[extended Roentgen Survey with an Imaging Telescope Array;][]{Predehl2021}. Rotation periods are available from \cite{Lovis2011} and \cite{yu2024}. The accumulated observations, including \vir, have the potential to expand the sample published by \cite{Metcalfe2025b} from 17 to 27 targets---a substantial increase that might improve our characterization of the gradual onset of WMB in old main-sequence stars.

The PLAnetary Transits and Oscillations of stars \citep[PLATO;][]{Rauer2025} mission is unlikely to expand the sample of stars with directly estimated wind braking torques, but it is expected to provide indirect evidence of WMB. The high-precision photometry from PLATO should yield reliable rotation periods for $\sim$1000 FGK stars with $M \le 1.2\ M_\odot$ that will also have precise radius, mass, and age estimates from asteroseismology \citep[][see also \citealt{Breton2024}]{Goupil2024}. However, only a few dozen targets will be bright enough for practical high S/N ratio Stokes~$V$ measurements from HARPSpol \citep[see also][]{Montalto2026}, currently the only high-resolution optical spectropolarimeter in the south \citep[for a proposed future instrument, see][]{Petit2026}. In addition, archival \xray data in the PLATO field are sparse, and eROSITA is relatively insensitive to the soft emission from inactive stars in the WMB regime. Consequently, although PLATO may provide many rotation periods, radii, and masses, the essential measurements to constrain magnetic field morphology and mass-loss rate will generally not be available. By contrast, the rich data set of rotation periods coupled with precise stellar properties should yield abundant evidence of WMB from the pile-up of stars near Ro$_{\rm crit}$ \citep[][]{Metcalfe2023a,Mathur2025} with a range of ages spanning the second half of main-sequence lifetimes. Such a ``long-period edge'' was discovered in the \textit{Kepler} sample \citep[][see also \citealt{Santos2021ApJS}]{McQuillan2014} and reproduced with WMB models by \cite{vanSaders2019}. Subsequent characterization of this sample by \cite{David2022} revealed the age diversity along the edge. An analogous data set from PLATO promises to enhance the depth and precision of indirect constraints on WMB over the next several years.

\begin{acknowledgements}
This work is based on observations collected at the European Organisation for Astronomical Research in the Southern Hemisphere under ESO programme 113.26SZ.001. This research was also supported by the International Space Science Institute (ISSI) in Bern, through ISSI International Team project 24-629 (Multi-scale variability in solar and stellar magnetic cycles).
ARGS, BL, LB, and RAG acknowledge financial support from the Centre national d’\'etudes spatiales (CNES), France (ROR: \url{https://ror.org/04h1h0y33}) within the framework of the GOLF and PLATO missions. ARGS also acknowledges the support from Funda\c c\~ao para a Ci\^encia e a Tecnologia (FCT) through the grant UID/04434/2025 and the work contract No.~2020.02480.CEECIND/CP1631/CT0001 (DOI: 10.54499/2020.02480.CEECIND/CP1631/CT0001).
TSM acknowledges support from NSF grant AST-2507890 and NASA grant 80NSSC25K7563. 
OK acknowledges support from the Swedish Research Council (grant agreement no.~2023-03667) and the Swedish National Space Agency.
DLB acknowledges support from NASA grant 80NSSC26K0635.
GTH acknowledges the support of the Science and Technology Facilities Council (STFC).
TLC is supported by FCT in the form of a work contract (2023.08117.CEECIND/CP2839/CT0004; DOI: 10.54499/2023.08117.CEECIND/CP2839/CT0004). This work was also supported by FCT under project \href{https://doi.org/10.54499/2024.15303.PEX}{2024.15303.PEX}.
GTH and MBN acknowledge support from the European Research Council (ERC) under the European Union’s Horizon 2020 research and innovation programme (CartographY G.A. n. 804752).
EC acknowledges support from PLATO ASI-INAF agreement no. 2026-30-HH.0 ``PLATO: preparation for the launch and phase E''.
SM acknowledges support from the Spanish Ministry of Science and Innovation with the grant no. PID2023-149439NB-C41. This work is part of grant CEX2025-001609-S, awarded to the Instituto de Astrof\'isica de Canarias under the Severo Ochoa Centre of Excellence program and funded by MICIU/AEI/10.13039/501100011033.\\

\textit{Software:} Matplotlib \citep{matplotlib}, NumPy \citep{numpy}, Seaborn \citep{seaborn}, pandas \citep{mckinney-proc-scipy-2010_pandas,reback2020pandas}, Astropy \citep{astropy:2013,astropy:2018,astropy:2022}, unpopular \citep{Hattori2022_unpopular}, pyTADACS (\citealt{Garcia2024}, Palakkatharappil et al. in prep.), reduce \citep{Piskunov2002}, PBjam \citep{Nielsen2021,Nielsen2025}, emcee~\citep{Foreman_Mackey2013}, FAMED \citep{Corsaro2020}, A2Z \citep{Mathur2010b}, pyA2Z \citep[in prep.]{Liagre2025}, pySYD \citep{Chontos2022}, YREC \cite{DemarqueYREC2008}, MESA \citep[e.g.][]{Paxton2011,Paxton2013}, GYRE \citep[e.g.][]{Townsend2013,Townsend2018}, SPInS \citep{lebreton2020}, AIMS \citep{rendle2019}.

\end{acknowledgements}

\bibliographystyle{aa}
\bibliography{61Vir}

\begin{appendix}

\section{TESS light curve preparation}\label{app:LC}

\begin{figure}[h]
    \centering
    \includegraphics[width=\linewidth]{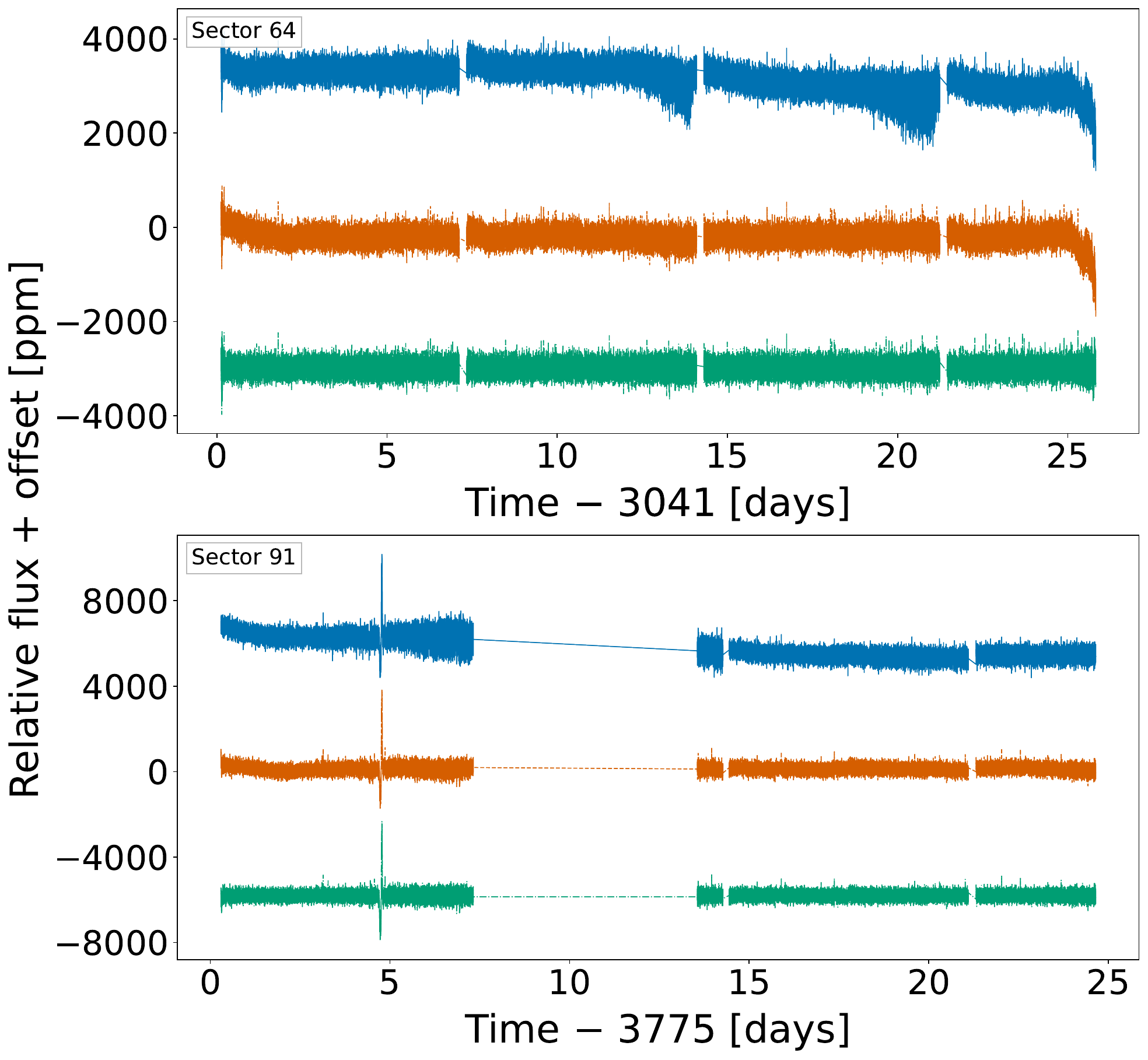}
    \caption{AOP light curves for Sectors 64 (top) and 91 (bottom), displaced for illustration purposes. In each case, the top blue curve represents the initial AOP light curve, the middle orange curve the AOP light curve after detrending against centroid position, and the bottom green curve the final light curve after detrending and filtering.}
    \label{fig:AOP-intLC}
\end{figure}

Figure~\ref{fig:AOP-intLC} shows the light curves corresponding to the intermediate steps of the TESS data preparation (blue and orange) together with the final AOP light curve (green), which we adopt in this work. The light curves are displaced vertically for illustration purposes. The top blue curves represent the initial AOP light curves for Sectors 64 (top panel) and 91 (bottom panel), while the middle orange curves show the AOP light curves after detrending against centroid position. Finally, the bottom green curves correspond to the final light curve after detrending and filtering, as described in Sect.~\ref{sec:TESSobs}. For Sector 64, the RMS (point-to-point) noise improves from 281.3 (163.9) ppm to 137.8 (132.8) ppm from top to bottom, while for Sector 91 the corresponding improvement is from 539.0 (258.4) ppm to 205.1 (165.7) ppm.

\section{Asteroseismic analyses}\label{app:seismic}

This section summarizes the different peakbagging procedures applied in this work. Table~\ref{tab:allseismic} lists the respective global seismic parameters, together with the literature values \citep{Lund2025}. Generally, \citet{Hookway2025} reported improved precision for the global seismic parameters obtained with \texttt{PBjam} (Sect.~\ref{app:pbjam}) compared to literature values obtained with other tools. This is reflected in the uncertainties listed in Table~\ref{tab:allseismic}. As for the individual mode properties, \texttt{PBjam} (Sect.~\ref{app:pbjam}) and \texttt{FAMED} (Sect.~\ref{app:famed}) took part in the analysis by \citet{Panetier2026}, and their performance was compared for a sample of TESS targets. Differences between \texttt{PBjam} and \texttt{FAMED} results may arise from both the low S/R and the different approaches adopted by the pipelines for mode identification and frequency extraction. \citet{Panetier2026} found good agreement in the recovered mode frequencies, although discrepancies can arise for individual modes, particularly in cases of marginal detections or ambiguous mode identification.

{\setlength{\extrarowheight}{2.5pt}
\begin{table}[h]\centering
\caption{Global asteroseismic parameters for \vir.}\label{tab:allseismic}
\begin{tabular}{c|c|c}
Method & $\Delta\nu \,{\rm(\mu Hz)}$ & $\nu_\text{max}\,{\rm(\mu Hz)}$ \\\hline\hline
\texttt{PBjam} & $138.0_{-0.1}^{+0.2}$ & $3133.8_{-93.3}^{+12.6}$ \\
\texttt{FAMED} & $137.5\pm5.0$ & $3352.7_{-136.0}^{+115.2}$\\
\texttt{A2Z} & $137.9\pm4.7$ & $3246\pm138$ \\
\texttt{pyA2Z} & $139.0\pm1.5$ & $3296\pm102$ \\
\texttt{pySYD} & $138.7\pm2.7$ & $3311.5\pm 182.6$ \\\hline
\citet[][\texttt{pySYD}]{Lund2025} & $138.6\pm1.3$ & $3099.8\pm101.0$ \\\hline\hline
\end{tabular}
\tablefoot{Parameters from each analysis tool (Sectors 64 and 91) and, for comparison, literature values (Sector 64).}
\end{table}
}

\subsection{\texttt{PBjam}}\label{app:pbjam}

\texttt{PBjam}~\citep{Nielsen2021,Nielsen2025}\footnote{\url{https://github.com/PBjam-projects/PBjam}} approaches peakbagging in a Bayesian framework and was applied following the method in~\citet{Hookway2025}. \texttt{PBjam} initially performs mode identification, informed by a prior distribution drawn from a dataset of spectrum parameters for thousands of previously analyzed stars. These are used to construct a model of the power spectrum allowing \texttt{PBjam} to evaluate the likelihood of observing the $\chi^2$-distributed power density spectrum given a proposed set of model parameters. The spectrum model is treated in two parts, the signal from the oscillation modes and the background power. The background signal is characterized with three Harvey profiles~\citep{Harvey1985,Kallinger2014} and a white noise term. The modes are modeled as a sum of Lorentzian profiles, with mode frequencies parameterized with an asymptotic relation and mode heights being modulated by a Gaussian envelope around a central \numax. The mode widths are approximated as constant for the purpose of mode identification. The posterior distribution of a set of model parameters given an observed power density spectrum is sampled using the \texttt{Dynesty} nested sampler~\citep{Speagle2020} for \texttt{Python}.

The results from the mode identification are passed to the second stage of \texttt{PBjam}, the detailed peakbagging. This stage is designed to allow more model flexibility by treating the individual mode frequencies, heights and widths as free parameters in the model. This allows the modes to be adjusted by effects not accounted for in the mode identification models, such as influences from acoustic glitches. The modes are once again characterized by Lorentzian profiles. $\beta$-distributed priors were applied to the mode frequencies with shape parameters $\alpha=\beta=5$. These priors were centered on the frequencies from the mode identification results with prior widths of $\pm\delta\nu_{0,2}$, where $\delta\nu_{0,2}$ is the average small frequency separation between the $\ell=2$ and $\ell=0$ modes. For the mode heights and widths we use normally distributed priors, centered on the mode identification results with standard deviations of $\pm50\%$ of the input values. The posterior distributions for the detailed peakbagging were sampled using the affine-invariant sampler in the \texttt{emcee}~\citep{Foreman_Mackey2013} \texttt{Python} package.

\begin{figure}[h]
    \centering
    \includegraphics[width=0.8\hsize]{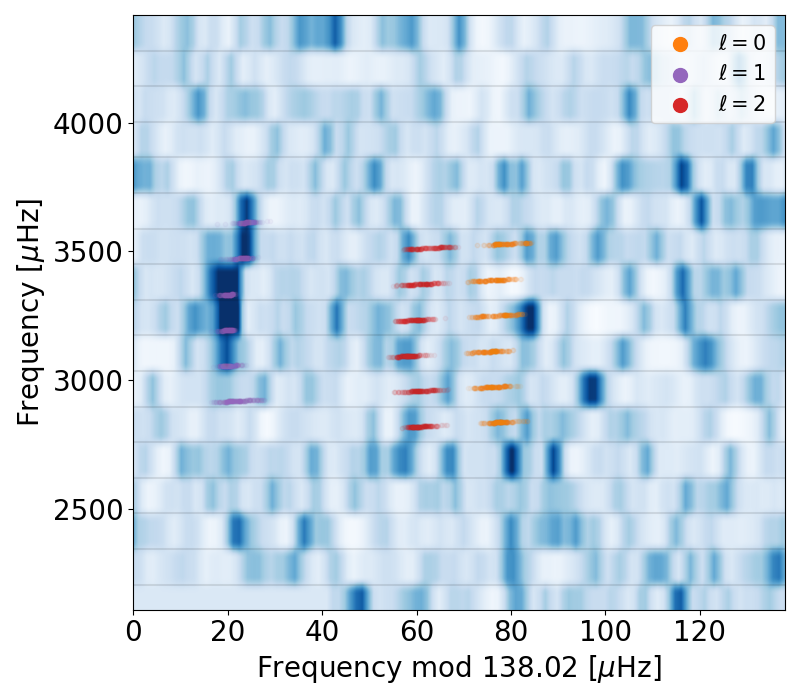}
    \caption{\'Echelle diagram for \vir from \texttt{PBjam}, where dark and light blue indicate high and low power, respectively. The semi-transparent circles represent the posterior distributions of the mode frequencies, with their horizontal extent reflecting the corresponding uncertainties.}
    \label{fig:echelle}
\end{figure}

\begin{figure}[h]
    \centering
    \includegraphics[width=0.85\hsize]{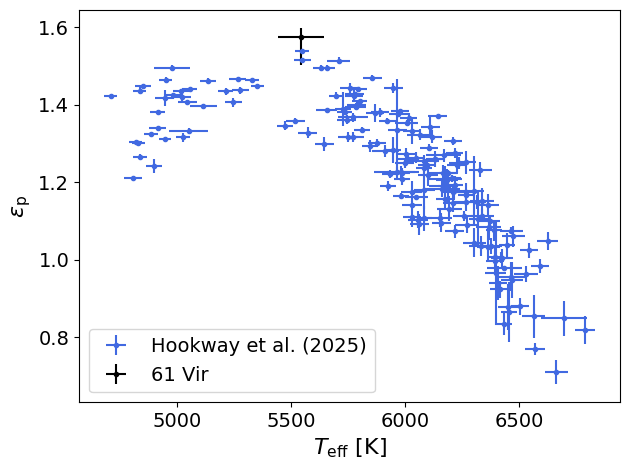}
    \caption{Phase offset $\varepsilon_\text{p}$ obtained with \texttt{PBjam} as a function of \teff. \vir is represented in black and for comparison the blue symbols show the sample in \citet{Hookway2025}.}
    \label{fig:epsilon}
\end{figure}

To complement the results presented in Sect.~\ref{sec:seismic} and Tables~\ref{tab1} and \ref{tab:allseismic}, Table~\ref{tab:ell1} lists the frequencies of the identified $\ell=1$ modes, while Fig.~\ref{fig:echelle} shows the \'{e}chelle diagram for \vir. Figure~\ref{fig:epsilon} shows the phase offset $\varepsilon_\text{p}$ as a function of \teff. The placement of \vir, compared with the K2\footnote{\citet{Howell2014}} sample in \citet{Hookway2025}, supports the current mode identification.

{\setlength{\extrarowheight}{2.5pt}
\begin{table}\centering
\caption{Frequencies for the \texttt{PBjam} detected $\ell=1$ modes in \vir.}\label{tab:ell1}
\begin{tabular}{ccccc}\hline\hline
$n$ & $\ell$ & $\nu$ ($\mu$Hz) & $\nu_\text{err-}$ ($\mu$Hz) & $\nu_\text{err+}$ ($\mu$Hz) \\\hline
19 & 1 & 2920.05 & 2.07 & 3.20 \\
20 & 1 & 3056.53 & 0.96 & 1.27 \\
21 & 1 & 3194.73 & 1.04 & 0.64 \\
22 & 1 & 3332.58 & 0.84 & 0.83 \\
23 & 1 & 3473.86 & 1.37 & 0.88 \\
24 & 1 & 3612.54 & 1.00 & 0.93 \\
\hline\hline\\
\end{tabular}
\end{table}
}

\subsection{\texttt{FAMED}} \label{app:famed}

For the extraction of the global asteroseismic properties of $\nu_\mathrm{max}$ and $\Delta\nu$ with \texttt{FAMED}, we perform a preliminary estimation of the background level in the stellar PSD through the adoption of the \texttt{Diamonds}+\texttt{Background} code\footnote{\url{https://github.com/EnricoCorsaro/DIAMONDS};\\ \url{https://github.com/EnricoCorsaro/Background}} \citep{Corsaro14,Corsaro17metallicity}, which adopts a background model consisting of three Harvey-like profiles for granulation-related signal, a Gaussian function for the oscillation power excess, and a flat white noise level for the instrumental noise. The fit of the background delivers the value of $\nu_\mathrm{max}$ and its associated 68\,\% Bayesian credible intervals. Once the background level is estimated, the \texttt{FAMED} pipeline is executed through its \texttt{GLOBAL} module for extracting $\Delta\nu$. Here, an autocorrelation function of the Averaged Shifted Envelope Function computed by \texttt{FAMED} is evaluated \citep[for more details see Sects.~2.2 and 4.2 of][]{Corsaro2020}, which automatically yields $\Delta\nu$ and its $1\sigma$ uncertainty. 

\subsection{\texttt{A2Z} and \texttt{pyA2Z}} 
\texttt{A2Z} \citep{Mathur2010b} searches for solar-like oscillations by computing the power spectrum of the power spectrum. However, given the low S/N ratio of the TESS data, the search was forced around 3000\,$\mu$Hz, providing a first estimate of $\Delta \nu$ but with a low confidence level for the p-mode detection ($< 80\%$). The background is fitted with two Harvey-like models \citep{Harvey1985} since the PSD is filtered, a Gaussian function for the p-mode bump, and a white noise component. The background with the Harvey-like models and the white noise is subtracted, and a new Gaussian function is fitted around the modes on a smoothed PSD, providing the frequency of maximum power. For more details, we refer to \citet{Mathur2010b}.

In addition, a new improved \texttt{Python} version of \texttt{A2Z}, called \texttt{pyA2Z} \citep[][Liagre et al. in prep.]{Liagre2025} is also applied. To measure \numax\ and $\Delta\nu$, \texttt{pyA2Z} first estimates and removes the background from the PSD using a non-parametric log-median filter. The background-corrected PSD is then searched for the region where the periodicity expected from the asteroseismic scaling relations is strongest, providing an initial estimate of \numax. A local background model, consisting of a power law and a Gaussian component, is subsequently fitted around this initial estimate. The centre of the Gaussian provides the final estimate of \numax, with its uncertainty obtained from the fit. Finally, the power spectrum of the PSD around \numax\ is used to identify the peak corresponding to $2/\Delta\nu$. A local Gaussian fit to this peak yields $2/\Delta\nu$, from which $\Delta\nu$ and its uncertainty are obtained by typical propagation.

\subsection{\texttt{pySYD}} 

\texttt{pySYD} \citep{Chontos2022} is an open-source adaptation of the IDL-based \texttt{SYD} \citep{SYD} pipeline, which uses a collapsed-ACF approach to crudely estimate and correct for the stellar background in order to automate global asteroseismology. The \texttt{pySYD} pipeline first performs an optimization in a Bayesian framework to identify the best-fit background model, which includes a mixture of Harvey-like profiles and a flat white noise component \citep{SYD}. The best-fit background model is then subtracted from the PSD to calculate a background-corrected power spectrum (BCPS). \texttt{pySYD} adopts the frequency with peak power in the heavily smoothed BCPS as \numax. An autocorrelation function of the BCPS was then calculated to estimate the characteristic frequency spacing. Due to highly correlated data and the stochastic nature of solar-like oscillations, parameter uncertainties provided by this pipeline are estimated through a bootstrapping technique, but refer to \citet{SYD} for more detail.

\section{Asteroseismic modeling}\label{app:modeling}

To verify the robustness of the stellar properties inferred from the asteroseismic modeling presented in Sect.~\ref{sec:seismic_model}, we modeled \vir using a different model grid and optimization tools, based on: a) the global seismic parameters; and b) the six individual $\ell=1$ frequencies. These additional runs provide an independent assessment of the impact of both the stellar model grid and the adopted seismic constraints.

The grid adopted here was generated with Modules for Experiments in Stellar Astrophysics \citep[\texttt{MESA}; e.g.][]{Paxton2011,Paxton2013,Paxton2018} and oscillation frequencies were computed with \texttt{GYRE} \citep[e.g.][]{Townsend2013,Townsend2018}. The grid covers masses of 0.60–1.20~$\text{M}_\odot$, metallicities $Z=0.001-0.031$, and mixing-length parameters $\alpha_\text{MLT}=1.0-3.0$. The models include gravitational settling, a time-dependent convection formalism based on \citet{Kuhfuss1986}, and the solar metal mixture from \citet{Asplund2009}. Further details on the model grid can be found in Costa et al.~(in prep.). 

We first modeled the star using only the atmospheric and global seismic parameters to provide a direct comparison with the adopted solution. In this case, the optimization was performed with \texttt{SPInS} \citep[Stellar Parameters Inferred Systematically;][]{lebreton2020}. The results from this run are listed in Table~\ref{tab:modeling} with the suffix ``global''. They are in reasonable agreement with the stellar properties inferred from the \texttt{YREC} solution.

Four additional runs were obtained using the frequencies of the identified $\ell=1$ modes with and without the surface correction by \citet{ball2014} and with two weighting schemes. In the \textit{absolute weighting} scheme, each individual observable (atmospheric parameter or mode frequency) contributes equally to the likelihood, whereas in the \textit{relative weighting} scheme, the ensemble of $\ell=1$ frequencies is given the same total weight as the atmospheric constraints. In these cases, \texttt{AIMS} \citep[Asteroseismic Inference on a Massive Scale;][]{rendle2019} was used for the optimization. The results for these four runs are summarized in Table~\ref{tab:modeling}, where the suffix ``$\ell=1$'' is used. The labels correspond to the following configurations:
\begin{enumerate}[A.]
    \item with surface correction and absolute weighting;
    \item with surface correction and relative weighting;
    \item without surface correction and absolute weighting;
    \item without surface correction and relative weighting.
\end{enumerate}

Different weighting schemes lead to similar results, indicating that the atmospheric and seismic constraints are mutually consistent. In contrast, larger differences are found between runs with and without the surface correction. These discrepancies likely arise from the limited number of detected modes and their relatively low S/N ratio, which reduces the constraining power of the seismic information. Furthermore, different model physics and surface correction prescriptions can also affect the inferred stellar properties and their uncertainties \citep[e.g.][]{Ozel2011,Nsamba2018}. Runs including the surface correction (A and B) for \vir also tend to show broader and more asymmetric posterior distributions. The results in Table~\ref{tab:modeling} also reflect the expected mass-age correlation when modeling a main-sequence star with limited seismic data. Nevertheless, the preferred model places 61 Vir on the main sequence with $\log\,g=4.442_{-0.012}^{+0.003}$ dex. Moreover, all \texttt{SPInS} and \texttt{AIMS} results remain compatible with the adopted \texttt{YREC} solution, supporting the robustness of the inferred stellar properties despite the different modeling approaches and limited seismic constraints.

{\setlength{\extrarowheight}{2.5pt}
\begin{sidewaystable}
\centering
\caption{Asteroseismic modeling for \vir.\label{tab:modeling}}
\begin{tabular}{cccccccccc}
\hline\hline
\multirow{2}{*}{Method} & Radius & Mass & Age & \teff & \metal & \logg & Luminosity & $\Delta\nu$\\
& ($\text{R}_\odot$) & ($\text{M}_\odot$) & (Gyr) & (K) & (dex) & (dex) & ($\text{L}_\odot$) & ($\mu$Hz)\\\hline

Input parameters & $0.945\pm0.015$ & $1.009\pm0.061$ & -- & $5571\pm44$ & $0.09\pm 0.03$ & $4.47\pm0.06$ & $0.773\pm0.036$ & $138.0_{-0.1}^{+0.2}$\\\hline

YREC\textsubscript{global} & $0.965^{+0.006}_{-0.026}$ & $0.941^{+0.017}_{-0.068}$ & $7.9^{+3.2}_{-1.0}$ & $5539_{-56}^{+50}$ & $0.08^{+0.01}_{-0.02}$ & $4.442_{-0.012}^{+0.003}$ & $0.786_{-0.049}^{+0.037}$ & $137.9^{+0.2}_{-0.3}$\\

SPInS\textsubscript{global} & $0.969\pm0.016$ & $0.930\pm0.031$ & $9.3\pm2.9$ & $5543\pm35$ & $0.09\pm0.03$ & $4.433\pm0.005$ & $0.800\pm0.025$ & $138.0\pm0.2$ \\
AIMS\textsubscript{$\ell\!=\!1$,A} & $0.953\pm0.011$ & $0.931\pm0.037$ & $8.7\pm3.4$ & $5556\pm36$ & $0.16\pm0.03$ & $4.449\pm0.008$ & $0.782\pm0.025$ & -- \\
AIMS\textsubscript{$\ell\!=\!1$,B} & $0.954\pm0.012$ & $0.935\pm0.038$ & $8.3\pm3.5$ & $5557\pm35$ & $0.16\pm0.03$ & $4.449\pm0.010$ & $0.784\pm0.025$ & -- \\
AIMS\textsubscript{$\ell\!=\!1$,C} & $0.953\pm0.006$ & $0.910\pm0.019$ & $11.4\pm1.6$ & $5572\pm32$ & $0.20\pm0.03$ & $4.438\pm0.003$ & $0.792\pm0.023$ & -- \\
AIMS\textsubscript{$\ell\!=\!1$,D} & $0.954\pm0.008$ & $0.913\pm0.024$ & $10.9\pm2.1$ & $5566\pm33$ & $0.19\pm0.03$ & $4.439\pm0.004$ & $0.790\pm0.023$ & -- \\
\hline\hline    
\end{tabular}
\tablefoot{Modeling results in comparison with the input parameters from spectroscopy, SED analysis, and asteroseismology. The adopted \texttt{YREC} solution is shown together with the complementary validation runs obtained with \texttt{SPInS} and \texttt{AIMS}.}
\end{sidewaystable}
}

\end{appendix}

\end{document}